\documentclass[aps,prd,twocolumn,superscriptaddress,reprint,amsmath,amssymb]{revtex4-2}

\usepackage{graphicx}
\usepackage[colorlinks]{hyperref}

\begin{document}
\title{Grid-adaptive simulation of extreme mass-ratio inspirals with\texorpdfstring{\\}{} a discontinuous Galerkin scheme}

\author{Jin-Bao Zhu}
\affiliation{Department of Physics, Nanchang University, Nanchang, 330031, China}
\affiliation{Center for Relativistic Astrophysics and High Energy Physics, Nanchang University, Nanchang, 330031, China}
\author{Chao-Wan-Zhen Wang}
\affiliation{School of Information Engineering, Gannan College of Science and Technology, Ganzhou, 341000, China}
\author{Tieguang Zi}
\affiliation{Department of Physics, Nanchang University, Nanchang, 330031, China}
\affiliation{Center for Relativistic Astrophysics and High Energy Physics, Nanchang University, Nanchang, 330031, China}
\author{Guo-Qing Huang}
\affiliation{Department of Physics, Nanchang University, Nanchang, 330031, China}
\affiliation{Center for Relativistic Astrophysics and High Energy Physics, Nanchang University, Nanchang, 330031, China}
\author{Fu-Wen Shu}
\email{shufuwen@ncu.edu.cn}
\affiliation{Department of Physics, Nanchang University, Nanchang, 330031, China}
\affiliation{Center for Relativistic Astrophysics and High Energy Physics, Nanchang University, Nanchang, 330031, China}

\begin{abstract}
Extreme-mass-ratio inspirals (EMRIs) is one of key target sources for future space-based gravitational-wave (GW) observatories.
Modeling their waveforms requires solving black-hole perturbation equations with point-particle sources containing Dirac delta functions and their derivatives.
The time-domain discontinuous Galerkin (DG) method can accurately handle these sources, but its fixed-grid implementation may lead to high computational costs.
We develop an adaptive grid method based on Alpert's (bi)orthogonal multiwavelets, which uses a binary-tree structure to refine or coarsen subdomains according to the detail coefficients.
The method can be implemented without modifying the underlying DG scheme.
Numerical tests show that the error introduced by adaptivity is mainly controlled by the coarsening threshold and decreases toward the DG discretization error as the threshold is reduced.
The adaptive grid automatically adjusts the subdomain configuration, eliminating manual trial and error in subdomain setup and reducing computational cost while maintaining accuracy.
For an eccentric-orbit simulation, the method achieves a speedup of approximately $4.5$ times compared with the fixed-grid approach.
\end{abstract}

\maketitle

\section{Introduction}

EMRIs, in which a stellar-mass compact object spirals into a massive black hole (MBH), are among the most promising GW sources for future space-based observatories, including the Laser Interferometer Space Antenna (LISA)\ \cite{AmaroSeoane:2007,LISA:2024hlh}, TianQin\ \cite{TianQin:2015yph,TianQin:2020hid}, and Taiji\ \cite{Ruan:2018tsw}.
A typical EMRI consists of a compact secondary, such as a stellar-mass black hole or neutron star, with mass $m_p\sim 1$--$100\,M_\odot$, orbiting a MBH with mass $M\sim 10^5$--$10^7M_\odot$.
Because of the extreme mass-ratio, $m_p/M\ll1$, the secondary can complete tens of thousands of orbital cycles in the strong-field region before the final plunge, generating long-duration GW signals that encode detailed information about the orbital dynamics and the spacetime geometry of the central MBH.
Accurate modeling of these signals will enable precision measurements of black-hole parameters and stringent tests of general relativity\ \cite{Glampedakis2006,Gair2013,Collins:2004ex,Barack:2006pq,Berry:2019wgg,Zi:2021pdp,Zi:2023pvl,Zi:2023omh,Du:2026xre,Kumar:2025jsi,Zi:2026cjb,Babak:2017,Khalvati:2025znb,Zi:2026cjb,Speri:2026ade}.

The small mass ratio makes black-hole perturbation theory a natural framework for modeling EMRI dynamics and gravitational radiation.
In this approach, the gravitational field is expanded perturbatively around the background spacetime of the primary black hole, with the secondary providing a point-particle source at leading order of mass-ratio.
The foundations of black-hole perturbation theory were established by Regge and Wheeler\ \cite{Regge:1957}, who derived the equation governing odd-parity gravitational perturbations of Schwarzschild black holes.
Zerilli\ \cite{Zerilli:1970,Zerilli:1970wzz} subsequently developed the corresponding even-parity formalism, while Moncrief\ \cite{Moncrief:1974am} established a gauge-invariant description of Schwarzschild perturbations.
The extension to rotating Kerr black holes was achieved through the Teukolsky formalism\ \cite{Teukolsky:1972my,Teukolsky:1973ha,Hughes:2021exa,Zhong:2026jnp}, which provides separable equations for gravitational and electromagnetic perturbations within the Newman-Penrose framework.
These developments form the theoretical basis for computing the perturbative gravitational radiation generated by compact objects orbiting Kerr massive black holes.

For the nonspinning black-hole background considered in this work, the Regge-Wheeler-Zerilli formalism allows the sourced gravitational perturbations to be decomposed into spherical-harmonic modes.
Each $(\ell,m)$ mode is then governed by a 1+1-dimensional inhomogeneous wave equation\ \cite{Regge:1957,Zerilli:1970,Martel:2005,Field:2009,Field:2022},
\begin{widetext}
\begin{equation}\label{eq:master}
-\partial_t^2\Psi_{\ell m} + \partial_x^2\Psi_{\ell m} - V_\ell(r)\Psi_{\ell m}
  = f(r)[G_{\ell m}(t,r)\delta(r-r_p(t))+F_{\ell m}(t,r)\delta'(r-r_p(t))],
\end{equation}
\end{widetext}
where $\Psi_{\ell m}$ is the master function, $\ell$ and $m$ denote the spherical-harmonic indices, and $V_\ell(r)$ is the corresponding effective potential.
The tortoise coordinate $x$ is defined by $x=r+2M\ln\bigl(\frac{r}{2M}-1\bigr)$, and $f(r)=1-2M/r$.
The particle trajectory is specified by $r_p(t)$, while $G_{\ell m}(t,r)$ and $F_{\ell m}(t,r)$ are ordinary coefficient functions in a neighborhood of the particle trajectory.
The Dirac delta distribution $\delta$ and its radial derivative $\delta'$ arise from the point-particle stress-energy tensor.

Although the spherical-harmonic decomposition reduces the perturbation problem to a collection of one-dimensional wave equations, their numerical solution remains challenging because of the distributional source terms.
In particular, the delta function and its derivative produce prescribed discontinuities in the master function and its derivatives depending on the geodesic trajectory\ \cite{Field:2009,Field:2022,Lousto:2005,Sopuerta:2006}.
A commonly used approach replaces the delta distribution with a narrow Gaussian profile, allowing the resulting equations to be solved using standard time-domain finite-difference schemes\ \cite{LopezAleman:2003,Khanna:2004,Sundararajan:2007,Sundararajan:2008,Harms:2014}.
However, this approximation introduces a finite-width regularization error, whose control requires an appropriate balance between the Gaussian width and the spatial resolution.
An alternative is provided by the time-domain DG method\ \cite{Teukolsky:2016,Field:2009,Field:2022,Vishal:2024,Vishal:2025}.
By placing the particle at an interface between adjacent computational subdomains, the distributional source can be incorporated analytically through the numerical fluxes.
This treatment avoids smoothing the point-particle source while preserving global spectral accuracy throughout the computational domain.

The DG method handles the point-particle source exactly, but it is formulated on a static grid.
For eccentric-orbit inspirals the solution develops localized, rapidly varying features that a uniform grid can resolve only by refining globally, which significantly increases the computational cost of evolutions.
To overcome this limitation, and motivated in part by the suggestion of adaptive mesh refinement in Ref.\ \cite{Vishal:2024}, we develop an adaptive grid method based on Alpert's biorthogonal multiwavelets \cite{Alpert:1993,Alpert:2002}.
It represents the one-dimensional grid as a binary tree \cite{HOVHANNISYAN:2014} and refines or coarsens it locally according to the numerical solution.

Our scheme automatically concentrates the grid resolution near the particle and in regions where the solution varies rapidly, using fewer subdomains than the static grid.
Particulalrly, in our eccentric-orbit simulation this reduces the runtime by about a factor of 4.5 at comparable accuracy.
More importantly, the grid adjusts itself automatically as the solution evolves, so no repeated manual tuning of the grid to the numerical solution is required.
Determining a suitable static grid can take considerable time and effort, and the grid must be sufficiently fine everywhere to cover the most demanding phase, which makes a single evolution expensive.
The adaptive grid avoids this global requirement by refining only where needed, making long evolutions more practical.
To the best of our knowledge, multiresolution adaptivity has not previously been applied to the time-domain solution of the EMRI master equation.

The remainder of this paper is organized as follows.
In Sec.\ \ref{sec:method}, we review the time-domain DG formulation and present the adaptive multiresolution method.
Sec.\ \ref{sec:simulation} describes the numerical experiments and evaluates the accuracy and computational performance of the adaptive scheme.
Our conclusions are presented in Sec.\ \ref{sec:conclusion}.
Additional implementation details are provided in the Appendix.

\section{Numerical method}\label{sec:method}

\subsection{Review of the DG method}\label{subsec:dg}

In this subsection we briefly review the DG method developed in Ref.\ \cite{Field:2009,Field:2022}, and we refer the reader to that paper for full details.

For an EMRI around a Schwarzschild black hole, the radial position $r_p(t)$ of the secondary varies with coordinate time, causing the delta distributional source in Eq.\ \eqref{eq:master} to move through the physical domain.
To accommodate this motion while maintaining the particle at a fixed subdomain, we introduce a time-dependent coordinate transformation from the physical coordinates $(t,x)$ to the computational coordinates $(\lambda,\xi)$, following Ref.\ \cite{Field:2009}.
The transformation is defined by
\begin{align*}
t &= \lambda, \nonumber\\
x &= a + \frac{x_p-a}{\xi_p-a}(\xi-a) \nonumber\\
  &+ \frac{(b-x_p)(\xi_p-a)-(x_p-a)(b-\xi_p)}{(\xi_p-a)(b-\xi_p)(b-a)}(\xi-a)(\xi-\xi_p). \label{eq:coordinate_transformation}
\end{align*}
Here, $a$ and $b$ denote the fixed boundaries of both coordinate domains, and $\xi_p$ is a constant in the computational coordinate.
This transformation is constructed using quadratic Lagrange interpolation through three points, ensuring that $x(\lambda,a)=a$, $x(\lambda,\xi_p)=x_p(\lambda)$, and $x(\lambda,b)=b$.
Consequently, the moving particle is mapped to the fixed computational location $\xi_p$, allowing it to remain at a subdomain interface throughout the evolution.

\begin{figure}[b]
\includegraphics{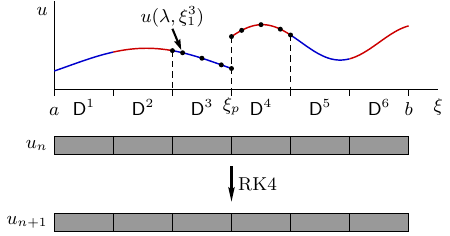}
\caption{Schematic of the DG discretization and time stepping.
The computational domain is divided into six uniform subdomains $\mathsf{D}^{1,2,3,4,5,6}$, each with $p=5$ solution points.
The discrete solution points in $\mathsf{D}^3$ and $\mathsf{D}^4$ are shown, and the blue and red curves are obtained by interpolating the numerical solution.
The solution is advanced from time level $n$ to $n+1$ with a RK4 method.}
\label{fig:discretization}
\end{figure}

One of the key features of the DG method is ``discontinuous'', in which the solution need to be  discretized.
As shown in Fig.\ \ref{fig:discretization}, the computational domain is divided into several subdomains, and the numerical solution is allowed to be discontinuous at the subdomain boundaries, different subdomains are coupled only through the shared boundary point.
For the $k$-th subdomain $\mathsf{D}^k$, the numerical solution, denoted by $\Psi_h^k$ or generically $u_h^k$, is represented by the interpolating polynomial
\begin{equation}\label{eq:uhdef}
u_h^k(\lambda,\xi)=\sum_{j=0}^{p-1}u(\lambda,\xi_j^k)\ell_j^k(\xi),\quad
\ell_j^k(\xi)=\prod_{\substack{i=0\\ i\neq j}}^{p-1}\frac{\xi-\xi_i^k}{\xi_j^k-\xi_i^k},
\end{equation}
where $\ell_j^k(\xi)$ is the $j$-th Lagrange polynomial on $\mathsf{D}^k$, and the nodes $\xi_j^k$ are obtained by a linear transformation from the Legendre-Gauss-Lobatto (LGL) nodes on the unit interval $[-1,1]$.
Eq.\ \eqref{eq:uhdef} can be written in vector form as
\begin{equation}
u_h^k(\lambda,\xi)=\boldsymbol{u}_h^k(\lambda)^{\rm T}\boldsymbol{\ell}^k(\xi),
\end{equation}
where
\begin{align*}
\boldsymbol{u}_h^k(\lambda) &=
  \big[u(\lambda,\xi_0^k),\dots,u(\lambda,\xi_{p-1}^k)\big]^{\rm T},\\
\boldsymbol{\ell}^k(\xi) &=
  \big[\ell_0^k(\xi),\dots,\ell_{p-1}^k(\xi)\big]^{\rm T}.
\end{align*}

The second key point of the DG method is ``Galerkin''.
As described in Ref.\ \cite{Field:2009}, its essence is that the residual of the discretized equation must be orthogonal to every basis function on each subdomain.
The inner products between the residual and the local Lagrange polynomials therefore vanish for all $j$.
Following the standard derivation procedure, Eq.\ \eqref{eq:master} can be written as the first-order discretized system
\begin{widetext}
\begin{subequations}\label{eq:dgsystem}
\begin{align}
& \partial_\lambda\boldsymbol{\Psi}^k_h
  - (\boldsymbol{\beta}^\xi\boldsymbol{\Phi})^k_h
  + \boldsymbol{\Pi}^k_h = 0, \\
& \partial_\lambda\boldsymbol{\Pi}^k_h
  + (D^k_M)^\mathrm{T}(\boldsymbol{\beta}^\xi\boldsymbol{\Pi})^k_h
  - (D^k_M)^\mathrm{T}(\boldsymbol{x}_\xi^{-2}\boldsymbol{\Phi})^k_h
  + (\boldsymbol{\Pi}\partial_\xi\boldsymbol{\beta}^\xi)^k_h
  + (\boldsymbol{x}_\xi^{-3}\boldsymbol{x}_{\xi\xi}\boldsymbol{\Phi})^k_h
  - (\boldsymbol{V}\boldsymbol{\Psi})^k_h
  = (M^k)^{-1}\bigl[-(f_\Pi^k)^*\boldsymbol{\ell}^k(\xi)\bigr]_{a^k}^{b^k}, \\
& \partial_\lambda \boldsymbol{\Phi}^k_h
  + (D^k_M)^\mathrm{T}(\boldsymbol{\beta}^\xi\boldsymbol{\Phi})^k_h
  - (D^k_M)^\mathrm{T}\boldsymbol{\Pi}^k_h
  = (M^k)^{-1}\bigl[-(f_\Phi^k)^*\boldsymbol{\ell}^k(\xi)\bigr]_{a^k}^{b^k}.
\end{align}
\end{subequations}
\end{widetext}
Here $\Phi=\partial_\xi\Psi$ and $\Pi=-\partial_t\Psi=\beta^\xi\Phi-\partial_\lambda\Psi$, boldface symbols denote vectors of nodal values, $D^k_M$ and $M^k$ are two matrices associated with the subdomain $\mathsf{D}^k$, and products such as $(\boldsymbol{\beta}^\xi\boldsymbol{\Phi})^k_h$ are understood componentwise.
The quantities $(f_\Pi^k)^*$ and $(f_\Phi^k)^*$ are the so-called numerical fluxes, tailored functions of only the discontinuous values of the numerical solution on the two sides of a subdomain interface.
The remaining symbols follow the notation of Ref.\ \cite{Field:2009}.

In summary, the idea of the DG method is to divide the computational domain into subdomains, represent the solution in each subdomain by an interpolating polynomial, and couple the subdomain solutions only through the values at the subdomain interfaces.
Given the boundary and initial conditions, the solution is advanced in time with a standard method such as fourth-order Runge-Kutta (RK4).
Fig.\ \ref{fig:discretization} illustrates the idea of the DG method.

\subsection{Adaptive grid method}\label{subsec:adaptive}

This subsection describes the idea of the adaptive grid method in detail, and the corresponding technical details are given in Appendices\ \ref{app:bases} and\ \ref{app:algo}.

\begin{figure}[t]
\includegraphics{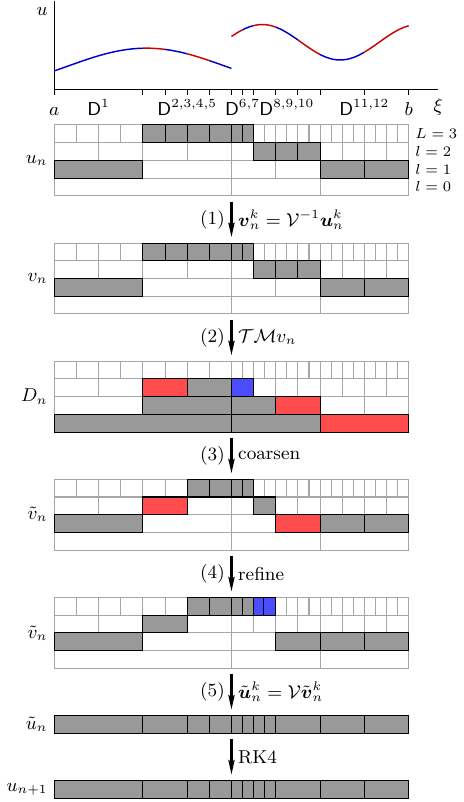}
\caption{Schematic of the adaptive grid workflow.}
\label{fig:flow}
\end{figure}

In the adaptive-grid formulation, the inspiraling secondary is modeled as a point particle located at $\xi_p$, which divides the computational domain into left and right regions.
These two regions are refined independently and may contain different numbers of subdomains, allowing the spatial resolution to adapt to the local structure of the perturbations on either side of the particle.
The adaptive grid follows a hierarchical \emph{tree} structure\ \cite{HOVHANNISYAN:2014}, in which each parent subdomain can be refined into two equal-length children, while two sibling subdomains can be coarsened by merging them into their common parent.
The light-gray lines in Fig.\ \ref{fig:flow} illustrate this hierarchical structure.
The grid consists of four refinement levels, $l=0,1,\ldots,L=3$.
At the coarsest level, $l=0$, the computational domain contains three subdomains: one to the left of the particle and two to its right.
The finest permitted level, $L=3$, corresponds to three successive binary refinements of the initial subdomains.

During time evolution, only the leaf subdomains are used in the DG discretization, whereas the internal nodes retain the hierarchical information required for refinement and coarsening.
Adaptivity modifies the number and sizes of the active subdomains while keeping the same number $p$ of interpolation points within each subdomain.
Crucially, refinement and coarsening are restricted to their respective sides of $\xi_p$, ensuring that the particle remains at an interface between adjacent subdomains.
This condition is automatically satisfied by the grid configuration in Fig.\ \ref{fig:flow}, since the left and right regions are refined independently and no subdomain is allowed to cross the particle interface.

The key of the adaptive grid is to dynamically adjust the density of the subdomains according to the solution.
To decide where to refine or coarsen, we need a local, scale-dependent measure of how well the solution is resolved on each subdomain.
For this purpose we adopt a multiresolution analysis based on Alpert's biorthogonal multiwavelets \cite{Alpert:1993,Alpert:2002}, which are compactly supported and polynomial-based, admit fast transforms on the binary-tree grid \cite{HOVHANNISYAN:2014}, and whose detail coefficients decay rapidly for smooth solutions, so that thresholding them yields a solution-adapted grid.

Next, we use the flowchart in Fig.\ \ref{fig:flow} to illustrate how the adaptive grid works.
At time level $n$, the grid consists of 12 non-uniform subdomains and carries the numerical solution $u_n$.
All the subdomains that make up the grid are leaves of the grid tree, and their distribution is indicated by the shaded squares in the first grid tree in Fig.\ \ref{fig:flow}, which is labeled with $u_n$ on its left.
The numerical solution $u_n$ can be advanced directly to $u_{n+1}$ on the same grid, even if it is non-uniform.
For the adaptive grid, however, we need to change the grid before the time advancement and project $u_n$ onto the new grid.
Specifically, this procedure consists of five steps:

\begin{enumerate}
\item[(1)]
  We first transform the nodal coefficients into modal coefficients.
  The numerical solution $u_n$ is represented by the interpolation nodal values, called nodal coefficients, whose basis functions are the Lagrange polynomials.
  Since the wavelet transform in step (2) is built on Legendre polynomials, we project $u_n$ onto the Legendre polynomial basis to obtain the modal coefficients $v_n$.
  The nodal coefficients $u_n$ and the modal coefficients $v_n$ differ only by a $p\times p$ Vandermonde-like matrix $\mathcal{V}$ \cite{Hesthaven:2008}, $\boldsymbol v_n^k=\mathcal{V}^{-1}\boldsymbol u_n^k$, where $k$ is the subdomain index and $\boldsymbol u_n^k$ and $\boldsymbol v_n^k$ are column vectors with $p$ entries.
\item[(2)]
  We fully decompose the modal coefficients using Eq.\ \eqref{eq:decomp} and threshold the resulting detail coefficients.
  In Fig.\ \ref{fig:flow}, $\mathcal{M}$ denotes the Alpert wavelet transform (decomposition) and $\mathcal{T}$ the thresholding operation.
  Consider a pair of sibling subdomains at level $l$, with modal coefficients $\boldsymbol{v}_n^{l,k-1}$ and $\boldsymbol{v}_n^{l,k}$.
  Applying the wavelet decomposition to this pair gives the approximation coefficients $\boldsymbol{A}_n^{l-1,k/2}$ and the detail coefficients $\boldsymbol{D}_n^{l-1,k/2}$.
  The approximation coefficients are exactly the modal coefficients of the parent subdomain, i.e., $\boldsymbol{v}_n^{l-1,k/2}=\boldsymbol{A}_n^{l-1,k/2}$.
  The detail coefficients represent the part of the solution on the pair that cannot be captured on the parent, and thus measure the local variation of the numerical solution: a small $\bigl\lVert\boldsymbol{D}_n^{l-1,k/2}\bigr\rVert_\infty$, the largest absolute coefficient over the three solution components, indicates that the parent already resolves the solution, while a large one signals that finer subdomains are required.
  In practice, we use two level-dependent thresholds $\epsilon_\mathrm{c}<\epsilon_\mathrm{r}$, which are halved at each coarser level, $\epsilon_l=\epsilon\,2^{l-L}$ with $L$ the finest level: the pair is merged into the parent if $\bigl\lVert\boldsymbol{D}_n^{l-1,k/2}\bigr\rVert_\infty<\epsilon_\mathrm{c}$, split if $\bigl\lVert\boldsymbol{D}_n^{l-1,k/2}\bigr\rVert_\infty\geq\epsilon_\mathrm{r}$, and left unchanged otherwise.
  The interval $[\epsilon_\mathrm{c},\epsilon_\mathrm{r}]$ suppresses repeated refinement and coarsening.
  The shaded squares in the third grid tree in Fig.\ \ref{fig:flow}, which is labeled with $D_n$ on its left, represent the detail coefficients, where we assume red squares to correspond to values less than $\epsilon_\mathrm{c}$, blue squares to values greater than $\epsilon_\mathrm{r}$, and gray squares to the remaining values.
  Note that if a square is red, no gray or blue square should appear above it in the grid tree.
  That is, a subdomain should never be refined and coarsened at the same time.
\item[(3)]
  We coarsen the grid by merging pairs of sibling subdomains whose detail coefficients are smaller than $\epsilon_\mathrm{c}$.
  For convenience, we use the pair $(l,k)$ to locate a subdomain in the grid tree, where $l$ is the level and $k$ is the index within that level.
  As shown in Fig.\ \ref{fig:flow}, the sibling subdomains $(3,5)$ and $(3,6)$ are merged into $(2,3)$, and $(2,7)$ and $(2,8)$ are merged into $(1,4)$.
  After merging, the two siblings are replaced by their parent, whose modal coefficients are simply the approximation coefficients, $\boldsymbol{v}_n^{l-1,k/2}=\boldsymbol{A}_n^{l-1,k/2}$; the detail coefficients are discarded.
  Note that the detail coefficients of the sibling subdomains $(1,5)$ and $(1,6)$ are also smaller than $\epsilon_\mathrm{c}$, but the grid is usually not coarsened down to level $0$ to avoid over-coarsening, so this pair is left unchanged.
  Since merging subdomains discards the detail coefficients, this is a source of error of the adaptive grid method, and a reasonable threshold is required to control the error.
\item[(4)]
  We refine the grid by splitting pairs of sibling subdomains whose detail coefficients are greater than or equal to $\epsilon_\mathrm{r}$.
  In Fig.\ \ref{fig:flow}, the detail coefficients of the sibling subdomains $(3,9)$ and $(3,10)$ are greater than $\epsilon_\mathrm{r}$, so this pair needs to be refined.
  However, it already lies at the finest level, so it simply remains at the finest level.
  The waves generated by the particle source propagate to the left and right of the particle.
  If the detail coefficients of a pair of sibling subdomains to the right of the particle exceed the threshold, the waves have already reached this pair, and for them to remain resolved at later times the right neighbor of this pair should also be refined by one level.
  Thus, in Fig.\ \ref{fig:flow}, the subdomain $(2,6)$ is split into $(3,11)$ and $(3,12)$.
  Of course, if the detail coefficients of a pair of sibling subdomains to the left of the particle exceed the threshold, then, besides refining this pair, the left neighbor of this pair should also be refined.
  The splitting is performed with Eq.\ \eqref{eq:comp}, in which the detail coefficients are simply set to zero.
  Because this is a zero-detail reconstruction, the splitting itself does not introduce error.
\item[(5)]
  We transform the modal coefficients back into nodal coefficients, obtaining the nodal coefficients $\tilde u_n$, i.e., $\tilde{\boldsymbol{u}}_n^k=\mathcal{V}\tilde{\boldsymbol{v}}_n^k$.
  This is merely the inverse of step (1).
  In our framework the time advancement is performed on the nodal coefficients.
\end{enumerate}
After step (5), we have finally projected the solution $u_n$ onto the new grid, obtaining $\tilde u_n$.
The curves interpolated from $u_n$ and $\tilde u_n$ almost coincide, which means that both represent the numerical solution at time level $n$, but the subdomains of $\tilde u_n$ have been redistributed according to the numerical solution.
Next, it is natural to advance the numerical solution to the next time level with RK4.

The following remarks are based on the experience we gained in this study.
The grid tree must be assigned a finest level; otherwise, the subdomains near the particle would be refined until the CFL condition is violated.
To implement the wavelet transform in step (2), a hash table or a doubly linked list is required.
The refinement strategy we use in step (4) is not complicated, and more sophisticated strategies can be found in Ref.\ \cite{HOVHANNISYAN:2014}, but our simplified strategy is already sufficient.
The grid does not need to be rebuilt before every time step, and can instead be adapted once every several time steps.

Some readers may realize that, if the adaptivity does not reduce the number of subdomains, the total computational cost would be larger than that of a static grid.
For circular orbits, we can indeed find an optimal static subdomain configuration through repeated trials, and for such a configuration the adaptive method is in fact slower.
However, the optimal static configuration can only be obtained after many trials, whereas the adaptive method requires no such effort, since the grid is automatically distributed according to the numerical solution.
Moreover, for eccentric orbits we always have to use a fine grid everywhere in order to resolve the local features, because the waves propagate.
Therefore, the benefit of the adaptive grid is twofold: first, it avoids the trial and error of finding a suitable static subdomain configuration; second, it reduces the computational time of a single evolution.
The former is perhaps the more significant.

\begin{figure*}[t]
\centering
\includegraphics{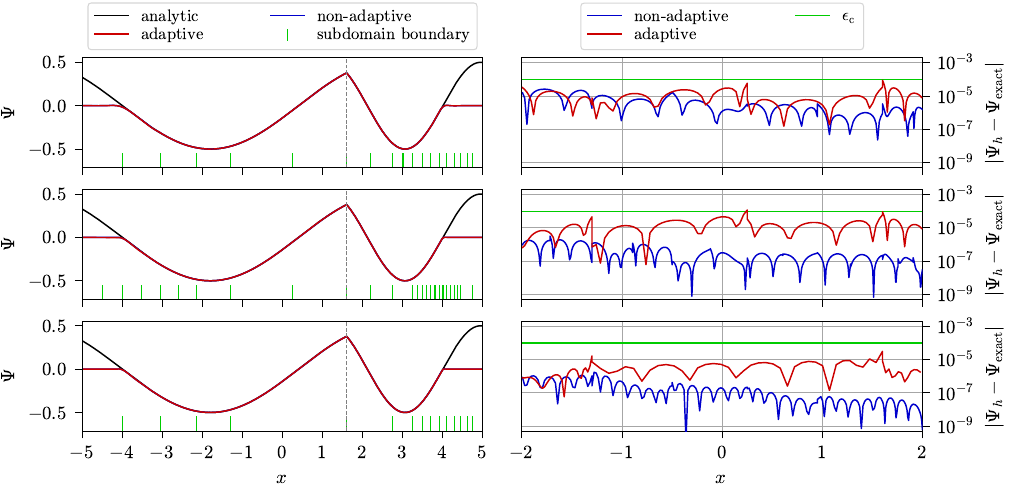}
\caption{Comparison between the static-grid and adaptive-grid numerical solutions.
Only the real part is shown in the figure; the imaginary part has nothing special.
The three rows correspond to the three combinations of subdomains and points per subdomain: the first row to 8+16 with $p=5$, the second row to 16+32 with $p=5$, and the third row to 8+16 with $p=10$.
Left column: the black line is the exact solution, the blue line is the static-grid numerical solution, and the red line is the adaptive-grid numerical solution; the boundaries of the adaptive grid at the final time are marked by the short green vertical segments.
Right column: the blue line is the error of the static-grid numerical solution relative to the exact solution, the red line is the error of the adaptive-grid numerical solution, and the green line is the value of $\epsilon_\mathrm{c}$.
The horizontal axis is the tortoise coordinate $x$.}
\label{fig:AMDG_411_comparison}
\end{figure*}

\begin{table*}[t]
\begin{ruledtabular}
\begin{tabular}{lcccccc}
 & \multicolumn{2}{c}{8+16, $p=5$}
 & \multicolumn{2}{c}{16+32, $p=5$}
 & \multicolumn{2}{c}{8+16, $p=10$} \\
\cline{2-3}\cline{4-5}\cline{6-7}
 & Static grid & Adaptive grid & Static grid & Adaptive grid & Static grid & Adaptive grid \\
\hline
Number of subdomains & $24$ & $19$ & $48$ & $26$ & $24$ & $16$ \\
Shortest runtime (ms) & $6.289$ & $4.724$ & $12.944$ & $6.900$ & $15.433$ & $10.079$ \\
$L^\infty$ error
 & $2.7\times10^{-5}$ & $9.1\times10^{-5}$
 & $3.2\times10^{-6}$ & $1.2\times10^{-4}$
 & $1.8\times10^{-6}$ & $3.2\times10^{-5}$ \\
\end{tabular}
\end{ruledtabular}
\caption{Static-grid versus adaptive-grid results for the three configurations.
The number of subdomains is evaluated at the final time $t_F=4$.
The runtime is the shortest time-stepping time over $20$ evolutions and excludes initialization.
The $L^\infty$ error is measured in $[-2,2]$.}
\label{tab:wave}
\end{table*}

\section{Numerical experiments and results}\label{sec:simulation}

\subsection{Forced 1+1 wave equation with trivial initial data}\label{subsec:wave}

To test the valid of our numerical method, we first compute a simple example, which has an analytic solution.
This is to solve the 1+1 wave equation as shown in Eq.\ (63) of Ref.\ \cite{Field:2009}
\begin{equation}\label{eq:forcedwave}
-\partial_t^2\Psi + \partial_x^2\Psi
  = \cos t\,\delta(x-vt) + \mathrm{i}\cos t\,\delta'(x-vt),
\end{equation}
which contains no potential term, i.e.\ $V(r)=0$.
Here $x_p(t)=vt$ is the trajectory of a particle moving uniformly with constant velocity $v$ ($|v|<1$).
Since Eq.\ \eqref{eq:forcedwave} is linear with real coefficients, its real and imaginary parts can be solved independently.
Writing $\Psi=\Psi_\mathrm{R}+\mathrm{i}\Psi_\mathrm{I}$, particular solutions of Eq.\ \eqref{eq:forcedwave} are
\begin{subequations}
\begin{align}
\Psi_\mathrm{R}(t,x) &= -\frac{1}{2}\sin\vartheta, \\
\Psi_\mathrm{I}(t,x) &= \frac{1}{2}\gamma^2[v+\operatorname{sgn}(x-vt)]\cos\vartheta,
\end{align}
\end{subequations}
with
\[
\vartheta=\gamma^2(t-xv-|x-vt|),\quad \gamma=(1-v^2)^{-1/2}.
\]
Here $\gamma$ is the Lorentz factor of the particle; the phase $\vartheta$ is constant along the two characteristics of the wave equation, so that $\Psi_\mathrm{R}$ and $\Psi_\mathrm{I}$ describe the radiation emitted by the uniformly moving particle.

We solve Eq.\ \eqref{eq:forcedwave} on both a static grid and an adaptive grid, and compare the numerical solutions with the exact analysical solution.
At the two physical boundaries we impose Sommerfeld boundary conditions \cite{Field:2009}.
We adopt the zero initial condition $\Psi=\Pi=\Phi=0$, and the source term is not smoothed \cite{Field:2009}.
We consider three combinations of subdomains and points per subdomain: 8+16 subdomains with $p=5$, 16+32 subdomains with $p=5$, and 8+16 subdomains with $p=10$, where the two numbers denote the subdomain counts to the left and to the right of the particle, respectively.
For the adaptive grid, all three configurations share the same finest level $L=3$, and the initial grid is uniform at this finest level.
The other parameters are set as follows: the computational domain $\xi\in[a,b]=[-5,5]$, the particle velocity $v=0.4$, the time step $\Delta t=0.002$, and the final time $t_F=4$; the refinement and coarsening thresholds are $\epsilon_\mathrm{r}=10^{-3}$ and $\epsilon_\mathrm{c}=10^{-4}$, and the grid is rebuilt every $20$ time steps.

At the final time, the numerical solutions are shown in the left column of Fig.\ \ref{fig:AMDG_411_comparison}.
For simplicity we consider only the real part, since the imaginary part exhibits no qualitatively different features.
From the solutions one can readily see that at the final time the particle is located at $x=1.6$, where the solution develops a kink, i.e., some kind of discontinuity.
One can also see that the wavefront lies at $|x|\approx4$; the wavefront is not smooth and passes through the interiors of the subdomains, so that a large number of subdomains are always concentrated around it, and the numerical deviation is relatively large near the wavefront.
This numerical solution is consistent with the physical picture.

\begin{figure*}[t]
\centering
\includegraphics{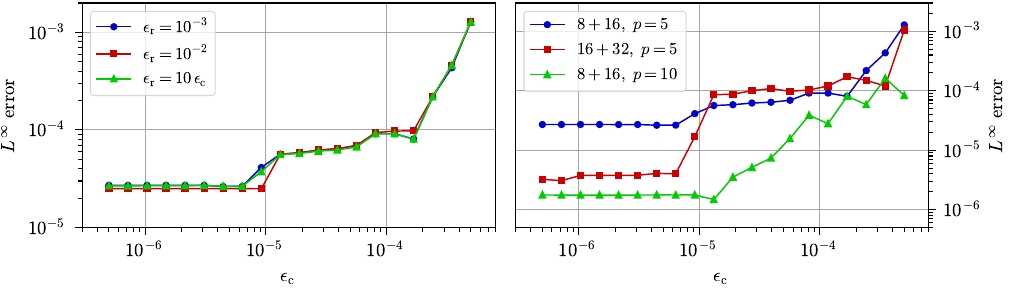}
\caption{$L^\infty$ error of the adaptive grid as a function of the coarsening threshold $\epsilon_\mathrm{c}$, with $\epsilon_\mathrm{c}\in[5\times10^{-7},5\times10^{-4}]$; the error is measured in $[-2,2]$.
Left panel: the influence of the refinement threshold for the 8+16, $p=5$ configuration; the blue circles, red squares, and green triangles correspond to $\epsilon_\mathrm{r}=10^{-3}$, $\epsilon_\mathrm{r}=10^{-2}$, and $\epsilon_\mathrm{r}=10\,\epsilon_\mathrm{c}$, respectively.
Right panel: the influence of the grid configuration with $\epsilon_\mathrm{r}=10^{-3}$ fixed; the blue circles, red squares, and green triangles correspond to the 8+16, $p=5$, the 16+32, $p=5$, and the 8+16, $p=10$ configurations, respectively.}
\label{fig:AMDG_411_epsc}
\end{figure*}

We have carried out several tests, these numerical results are collected in Table \ref{tab:wave}.
The table lists, for each of the three configurations and for both the static and the adaptive grid, the number of subdomains at the final time, the shortest runtime, and the $L^\infty$ error.
Since the adaptive grid is rebuilt from the numerical solution, the subdomains are usually compressed in the smooth regions of the solution, so that the total runtime is smaller.
The grid adaptivity thus offers two benefits: it avoids the repeated trial and error needed to find a suitable subdomain configuration, and it reduces the runtime of a single evolution.
This convenience comes at a price, however: since coarsening discards fine details of the solution, the adaptive error is always larger than the static-grid error, as can be seen from both Table \ref{tab:wave} and the right column of Fig.\ \ref{fig:AMDG_411_comparison}.
Fortunately, the adaptive error is controllable; from Table \ref{tab:wave} one sees that it is of the same order as $\epsilon_\mathrm{c}$.

\subsection{Adaptive error analysis}\label{subsec:error}

The adaptive grid has two sources of error.
One is the DG discretization error, which is controlled by the number of points per subdomain and by the subdomain length, and is also present on a static grid.
The other comes from merging sibling subdomains, which, as shown in step (3) of the adaptive workflow, discards the details of the pair, Eq.\ \eqref{eq:decomp}.
The DG discretization error is not induced by the grid change, so here we only need to study the dependence of the error on $\epsilon_\mathrm{c}$.
The magnitude of the discarded details is controlled by $\epsilon_\mathrm{c}$, so the adaptive error can be expected to correlate with $\epsilon_\mathrm{c}$.

We first test how the adaptive error depends on the two thresholds.
Fixing the 8+16, $p=5$ configuration, we vary $\epsilon_\mathrm{c}$ over $[5\times10^{-7},5\times10^{-4}]$ and consider three choices of the refinement threshold: $\epsilon_\mathrm{r}=10^{-3}$, $\epsilon_\mathrm{r}=10^{-2}$, and $\epsilon_\mathrm{r}=10\,\epsilon_\mathrm{c}$.
The results are shown in the left panel of Fig.\ \ref{fig:AMDG_411_epsc}.
For $\epsilon_\mathrm{c}\lesssim10^{-5}$ the error is independent of both thresholds and saturates at about $2.7\times10^{-5}$, which is the DG discretization error of this configuration; for larger $\epsilon_\mathrm{c}$ the error grows with $\epsilon_\mathrm{c}$.
Most importantly, the three curves almost coincide over the whole range.
This confirms that the adaptive error is governed by the coarsening threshold $\epsilon_\mathrm{c}$ and is essentially insensitive to $\epsilon_\mathrm{r}$.
In practice, therefore, one may fix $\epsilon_\mathrm{r}$ to any value somewhat larger than $\epsilon_\mathrm{c}$ and tune only the single parameter $\epsilon_\mathrm{c}$ to reach the desired accuracy.

We next test how the adaptive error depends on the grid configuration.
With $\epsilon_\mathrm{r}=10^{-3}$ fixed, we consider the three configurations 8+16 with $p=5$, 16+32 with $p=5$, and 8+16 with $p=10$, and again vary $\epsilon_\mathrm{c}$ over $[5\times10^{-7},5\times10^{-4}]$.
The results are shown in the right panel of Fig.\ \ref{fig:AMDG_411_epsc}.
For small $\epsilon_\mathrm{c}$ each curve saturates at its own DG discretization error, about $2.7\times10^{-5}$ for 8+16 with $p=5$, $3.1\times10^{-6}$ for 16+32 with $p=5$, and $1.8\times10^{-6}$ for 8+16 with $p=10$; increasing the number of subdomains or the number of points per subdomain lowers this floor.
As $\epsilon_\mathrm{c}$ increases, the error eventually grows for all three configurations, showing that coarsening takes over from the DG discretization as the dominant error source.
The accuracy is therefore limited by two effects.
For small $\epsilon_\mathrm{c}$ the dominant error is the DG discretization error, and it can be reduced by using more subdomains or more points per subdomain.
For large $\epsilon_\mathrm{c}$ the dominant error is the coarsening error, and it can be reduced by decreasing $\epsilon_\mathrm{c}$.

We have repeated the above tests for other parameter configurations, they have the same qualitative behavior, although we cannot present all of them here.
The adaptive error is therefore controllable.
When $\epsilon_\mathrm{c}$ is not too small, it provides an estimate of the order of magnitude of the adaptive error.
If decreasing $\epsilon_\mathrm{c}$ no longer reduces the error, the DG discretization error has become dominant, and one should instead increase the number of subdomains or the number of points per subdomain.

\begin{table*}[t]
\begin{ruledtabular}
\begin{tabular}{lccccc}
Luminosity & \multicolumn{2}{c}{This work} &
\multicolumn{3}{c}{Ref.\ \cite{Field:2009}} \\
\cline{2-3}\cline{4-6}
& static grid & adaptive grid & read off & extract & FR \\
\hline
$m_p^{-2}\sum_{m=-2}^{2}\langle\dot E_{2m}\rangle$ &
$1.571581\times10^{-4}$ & $1.571581\times10^{-4}$ &
$1.57146\times10^{-4}$ & $1.57120\times10^{-4}$ & $1.57131\times10^{-4}$ \\
$m_p^{-2}\sum_{m=-2}^{2}\langle\dot L_{2m}\rangle$ &
$2.092965\times10^{-3}$ & $2.092965\times10^{-3}$ &
$2.09297\times10^{-3}$ & $2.09220\times10^{-3}$ & $2.09221\times10^{-3}$
\end{tabular}
\end{ruledtabular}
\caption{Total $\ell=2$ luminosities, compared with the results of Ref.\ \cite{Field:2009}.
The results of this work are read off at the outer boundary.
Here ``extract'' refers to the Abrahams-Evans flatspace extraction \cite{Abrahams:1988,Abrahams:1990} of the waveform at infinity, and ``FR'' to the frequency-domain results \cite{Tanaka:1993}.}
\label{tab:eccentric_lum}
\end{table*}

\subsection{Modeling EMRI on an eccentric  orbit}\label{subsec:bhpert}

We now consider a relatively realistic physical scenario \cite{Field:2009}: a point particle of mass $m_p$ moves on a bound, eccentric geodesic in the equatorial plane of a Schwarzschild black hole of mass $M$, and we study the gravitational radiation that it emits.
At leading order the perturbation is dominated by the quadrupole ($\ell=2$) sector, and for each $(\ell,m)$ mode the master function $\Psi_{\ell m}$ obeys the forced wave equation \eqref{eq:master}.
The perturbations separate into a polar and an axial parity, governed respectively by the Zerilli \cite{Zerilli:1970} and Regge-Wheeler \cite{Regge:1957} potentials
\begin{align}
&V^{\mathrm Z}_\ell(r) = \frac{2f(r)}{(n_\ell r+3M)^2}\times \nonumber\\
&\qquad\biggl[n_\ell^2\biggl(1+n_\ell+\frac{3M}{r}\biggr)+\frac{9M^2}{r^2}\biggl(n_\ell+\frac{M}{r}\biggr)\biggr],\label{eq:potZ}\\
&V^{\mathrm{RW}}_\ell(r) = \frac{f(r)}{r^2}\biggl[\ell(\ell+1)-\frac{6M}{r}\biggr],\label{eq:potRW}
\end{align}
with master functions $\Psi^{\mathrm{ZM}}_{\ell m}$ and $\Psi^{\mathrm{CPM}}_{\ell m}$.
Here $n_\ell=(\ell+2)(\ell-1)/2$, while the source functions $F_{\ell m}(t,r)$ and $G_{\ell m}(t,r)$ are ordinary functions determined by the particle's stress-energy tensor. The formulas and details may be found in Ref.\ \cite{Field:2009}.
Because the particle moves in the equatorial plane, the source excites only polar modes with even $\ell+m$ and axial modes with odd $\ell+m$, so that for $\ell=2$ we must evolve the polar modes $m=0,\pm2$ together with the axial modes $m=\pm1$.
The trajectory that sources the right-hand side of \eqref{eq:master} is prescribed independently of the wave equation: it is a timelike geodesic parametrized by the eccentricity $e$ and the semi-latus rectum $p_\mathrm{s}$, with $r_p(t)=p_\mathrm{s}M/(1+e\cos\chi(t))$ and $(r_p(t),\phi_p(t))$ obtained by integrating the geodesic equations as Ref.\ \cite{Field:2009}.

Throughout we work in the geometry units, taking $M=1$ in the computation.
We consider the eccentric orbit with $(e,p_\mathrm{s})=(0.76412402,\allowbreak 8.75456059)$.
The computational domain is $\xi\in[\xi_\mathrm{min},\allowbreak\xi_\mathrm{max}]$, with $\xi_\mathrm{min}=x_\mathrm{min}=-200$ and $\xi_\mathrm{max}=x_\mathrm{max}=x(r=1000)=1000+2\log(499)\simeq1012.43$.
At the left boundary we impose the Sommerfeld (outgoing) boundary condition \cite{Field:2009}, and at the right boundary we use the convolution radiation boundary condition \cite{Field:2009,Lau:2004,Lau:2005}.
For the static grid we use 45+200 subdomains, with $45$ to the left of the particle and $200$ to the right, and $p=21$ points on each subdomain.
For the adaptive grid we start from a comparable uniform grid of 48+192 subdomains with finest level $L=4$, using the refinement and coarsening thresholds $\epsilon_\mathrm{r}=10^{-4}$ and $\epsilon_\mathrm{c}=10^{-6}$.
We adopt trivial (zero) initial data and switch the source on smoothly with $\tau=400$ and $\delta=2\times10^{-4}$.
The time step is $\Delta t=0.01$ and we evolve to $t_F=4600$, about $5.9$ radial periods, so that the luminosities can be averaged over four complete radial periods.

\begin{figure*}[t]
\centering
\includegraphics{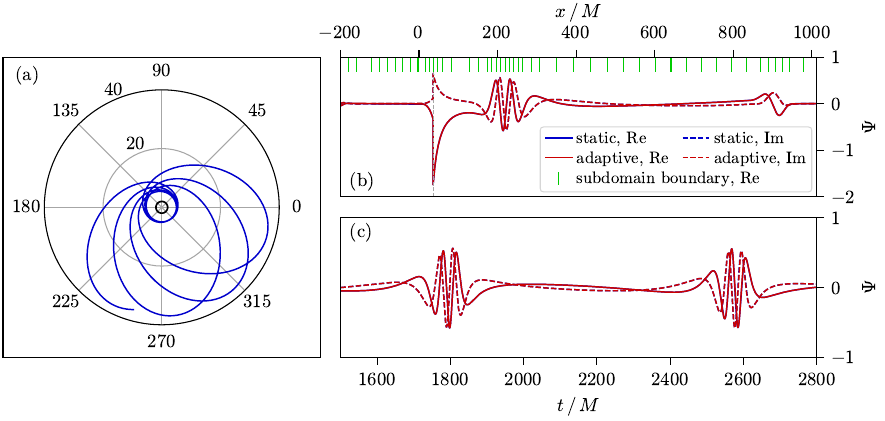}
\caption{Panel (a): the particle orbit with $(e,p_\mathrm{s})=(0.76412402,8.75456059)$ in the equatorial plane, shown in the $(r,\phi)$ system; the small inner circle is the horizon.
In panels (b) and (c) the blue and red lines are respectively the static-grid and adaptive-grid solutions, with the solid and dashed lines showing the real and imaginary parts of the polar master function $\Psi^{\mathrm{ZM}}_{22}$.
Panel (b): the solution at $t=1000M$ as a function of the tortoise coordinate $x$, where the short green vertical segments show the grid distribution of the adaptive real-part solution at that time.
Panel (c): the waveform read off at the outer boundary $x=b$ ($r=1000M$) as a function of $t$.
The static and adaptive solutions are indistinguishable at this scale.}
\label{fig:AMDG_423}
\end{figure*}

To verify the reliability of our implementation, we read off the total $\ell=2$ luminosities at the outer boundary $x=b$, averaged over four complete radial periods; the results are collected in Table \ref{tab:eccentric_lum}.
The luminosities agree closely with each of the read-off, extract, and FR values reported in Ref.\ \cite{Field:2009}.
Remarkably, the static and adaptive grids agree with each other to within a relative difference of only $4\times10^{-8}$.

Beyond the integrated luminosities, we have carried out a number of other tests of the adaptive grid in this physical setting, using a lighter configuration.
The results are shown in Fig.\ \ref{fig:AMDG_423}; throughout we use $p=10$, the same 48+192 subdomains, and the same time step and boundary conditions as above.
We evolve the real and imaginary parts separately.
Panel (a) shows the particle orbit, which is computed in advance.
Panels (b) and (c) compare the static-grid and adaptive-grid solutions of the $\ell=m=2$ polar master function $\Psi^{\mathrm{ZM}}_{22}$, using the same adaptive thresholds as above.
Panel (b) shows a snapshot of the solution at $t=1000M$, the source being switched on with $\tau=200$ and $\delta=2\times10^{-3}$.
Panel (c) shows the waveform read off at the outer boundary $x=b$ ($r=1000M$), for $\tau=400$ and $\delta=2\times10^{-3}$ and evolved to $t_F=3000M$.

Panel (b) shows the grid distribution of the adaptive solution: the subdomains are concentrated in the neighbourhood of the particle and in the region where the solution varies rapidly, while they are sparse where the solution varies only slowly.
This is a sensible use of the computational resources and is expected from the multiresolution criterion of Sec.\ \ref{subsec:adaptive}.
Although the grid is initialised with $240$ subdomains, at $t=1000M$ panel (b) contains only $48$ subdomains.
Panel (c) shows a waveform extracted during the evolution; it exhibits the characteristic features of an eccentric EMRI, namely a sequence of sharp bursts separated by the radial period and emitted as the particle sweeps through pericenter, with a much lower, slowly varying tail in between.
Table\ \ref{tab:eccentric} summarizes the final subdomain counts, runtime, speed-up, and the $L^\infty$ difference between the two numerical solutions of Fig.\ \ref{fig:AMDG_423}(c).
From the results in the table, we can see that the improvement in computational efficiency is significant.
Since no analytic solution exists, we can only give the $L^\infty$ difference between the two numerical solutions of Fig.\ \ref{fig:AMDG_423}(c).
Because this difference is small, the static and adaptive solutions are very close to one another and overlap in the figure, so that the two cannot be distinguished.

\begin{table}[t]
\begin{ruledtabular}
\begin{tabular}{lcc}
 & Static grid & Adaptive grid \\
\hline
Final subdomains & $240$ & $64$ (Re), $68$ (Im) \\
Runtime (s) & $218.4$ & $48.1$ \\
Speed-up & --- & $4.5$ \\
\hline
$L^\infty$ difference & \multicolumn{2}{c}{$7.7\times10^{-4}$} \\
\end{tabular}
\end{ruledtabular}
\caption{Computational cost and $L^\infty$ difference for panel (c) of Fig.\ \ref{fig:AMDG_423}.
For the adaptive grid, $64$ and $68$ are the final subdomain counts in the real and imaginary parts, respectively.
The runtime is the sum of the two evolutions.}
\label{tab:eccentric}
\end{table}

As mentioned earlier, the adaptive grid has two benefits: it removes the need to determine the subdomain configuration manually, and it can reduce the cost of a single evolution.
For the case of Fig.\ \ref{fig:AMDG_423}(c), we have tested three different initial subdomain configurations.
The results are collected in Table\ \ref{tab:eccentric_init}.
Table\ \ref{tab:eccentric_init} shows that, for the same parameters, different initial subdomain configurations converge to similar final subdomain counts, with comparable runtimes and $L^\infty$ differences.
This confirms the first benefit of the adaptive grid.
As for the second benefit, we have carried out several tests (not listed here), all of which lead to the same conclusion: the improvement in single-run efficiency depends on the subdomain compression ratio.
For low-eccentricity or circular orbits, the chagnes of source term of point-particle is not drastic, thus the solution is smooth and its features are uniformly distributed, and we can choose the initial (static) grid to be close to the final subdomain distribution, so the subdomain compression ratio is very low and there is essentially no improvement in single-run efficiency.
Therefore, for low-eccentricity or circular orbits, the significance of the adaptive grid lies in eliminating the need for manual searches for a suitable grid.
For highly eccentric orbits such as the one in Fig.\ \ref{fig:AMDG_423}, the solution has localized propagating features, so the adaptive grid has a high subdomain compression ratio for such problems and can therefore improve the single-run efficiency.

\begin{table}[t]
\begin{ruledtabular}
\begin{tabular}{cccc}
Initial grid & Final subdomains & Runtime (s) & $L^\infty$ difference \\
\hline
24+96 & 65(Re), 68(Im) & $48.0$ & $7.7\times10^{-4}$ \\
48+192 & 64(Re), 68(Im) & $48.1$ & $7.7\times10^{-4}$ \\
64+256 & 69(Re), 65(Im) & $53.0$ & $8.9\times10^{-5}$ \\
\end{tabular}
\end{ruledtabular}
\caption{Effect of the initial adaptive subdomain configuration for the run in Fig.\ \ref{fig:AMDG_423}(c).
Except for the initial subdomain configuration, all other parameters are the same as in Fig.\ \ref{fig:AMDG_423}(c).
The runtime is the sum of the real and imaginary parts, and the static-grid (48+192) runtime is $218.4\,\mathrm{s}$.
The last column is the $L^\infty$ difference between the adaptive and static solutions.}
\label{tab:eccentric_init}
\end{table}

\section{Conclusion}\label{sec:conclusion}

We have developed an adaptive-grid method for time-domain black hole perturbation equation calculations within the DG framework of Ref.\ \cite{Field:2009}.
The method employs Alpert's biorthogonal multiwavelets\ \cite{Alpert:1993,Alpert:2002} to represent the computational grid as a hierarchical binary tree, enabling local refinement and coarsening according to the multiwavelet detail coefficients.
Grid adaptation is performed through the decomposition and reconstruction procedures in Eqs.\ \eqref{eq:decomp} and \eqref{eq:comp}, while preserving the underlying DG discretization and its treatment of the distributional point-particle source.
Consequently, the adaptive procedure can be incorporated into an existing DG solver without modifying its fundamental numerical formulation.

We first validated the method using a forced 1+1-dimensional wave equation with a known analytical solution.
The numerical results reproduce the analytical solution and demonstrate that the computational grid responds dynamically to the spatial structure of the evolving field.
A systematic error analysis further shows that, within the parameter range considered, the numerical accuracy is relatively insensitive to the refinement threshold $\epsilon_{\mathrm r}$, whereas the additional error introduced by adaptivity is primarily controlled by the coarsening threshold $\epsilon_{\mathrm c}$.
Decreasing $\epsilon_{\mathrm c}$ systematically reduces this error until the overall numerical accuracy is limited by the underlying DG discretization.
We subsequently applied the method to the Regge-Wheeler-Zerilli perturbation equations sourced by a point particle on an eccentric Schwarzschild orbit.
The adaptive solutions agree with the corresponding reference results while reducing the computational cost.
In the eccentric-orbit configuration examined here, the adaptive method achieves a speedup of approximately $4.5$ at comparable numerical accuracy.

The principal advantage of the proposed method is its ability to allocate computational resolution dynamically according to the local features of the solution, including the particle location and propagating wavefronts.
Unlike a prescribed static subdomain configuration, the adaptive grid automatically refines regions requiring higher resolution and coarsens regions where the solution is sufficiently smooth.
This substantially reduces the need for manual grid optimization and avoids maintaining unnecessarily fine spatial resolution throughout the computational domain.
Although coarsening introduces an additional approximation error, the multiwavelet threshold provides a systematic means of controlling its magnitude.
The resulting balance between accuracy and computational cost makes adaptive multiresolution DG methods particularly attractive for long-duration perturbative evolutions with localized and time-dependent structures.

The present implementation represents an initial application of multiwavelet-based grid adaptivity to time-domain EMRI perturbation calculations, and several extensions remain to be explored.
Further improvements in the refinement strategy, data structures, and numerical implementation may provide additional computational savings.
Although our calculations are restricted to one spatial dimension, the multiresolution framework can, in principle, be extended to higher-dimensional problems\ \cite{Gerhard:2016}.
An important direction is to develop adaptive DG solvers for perturbations of rotating Kerr black holes and for gravitational self-force calculations\ \cite{Vishal:2024,Vishal:2025,Vu:2026,Zhang:2026,Cownden:2026msq}.
Such extensions will require appropriate treatments of the corresponding perturbation equations, particle sources, and multidimensional grid structures.
Nevertheless, the present results demonstrate that multiwavelet-based adaptivity provides a promising approach to improving the computational efficiency of time-domain black-hole perturbation calculations relevant to precision EMRI waveform modeling.

\section{Acknowledgments}
The work is funded by the National Natural Science Foundation of China with Grants No.~12375049, No.~12405059, No.~12165013 and No.~12505087, the Startup Fund for Advanced Talents of Nanchang University with Grant No.~28170256, Key Program of the Natural Science Foundation of Jiangxi Province under Grant No.~20232ACB201008, the Ganpo High-Level Innovative Talent Program with No.~gpyc20240060, the Ganpo Talent Support Program with No.~gpjc20260105.

\appendix

\section{Nodal and modal bases}\label{app:bases}

In Sec.\ \ref{subsec:dg}, we reviewed the nodal DG method developed in Ref.\ \cite{Field:2009}.
In this method, the solution on each subdomain is represented by the Lagrange interpolating polynomial at the LGL nodes,
\begin{equation}\label{eq:appnodal}
u_h(\xi)=\sum_{i=0}^{p-1}u_i\,\ell_i(\xi),
\end{equation}
which is Eq.\ \eqref{eq:uhdef}, where the basis functions satisfy $\ell_i(\xi_j)=\delta_{ij}$.
The quantities $u_i=u_h(\xi_i)$ are the nodal coefficients, i.e., the values of the solution at the interpolation nodes.
In addition to the interpolating polynomial, the solution can also be expanded in Legendre polynomials,
\begin{equation}\label{eq:appmodal}
u_h(\xi)=\sum_{i=0}^{p-1}v_i P_i(\xi),
\end{equation}
where $P_i(\xi)$ is the standard Legendre polynomial and $v_i$ are the modal coefficients.

Consider the $j$-th LGL node $\xi_j$, then
\begin{equation}
u_j=u_h(\xi_j)=\sum_{i=0}^{p-1}v_i P_i(\xi_j).
\end{equation}
In matrix form this is
\begin{equation}\label{eq:appuv}
\boldsymbol{u}=\mathcal{V}\boldsymbol{v},
\end{equation}
where $\boldsymbol{u}=(u_0,\dots,u_{p-1})^\mathrm{T}$, $\boldsymbol{v}=(v_0,\dots,v_{p-1})^\mathrm{T}$, and $\mathcal{V}$ is a Vandermonde-like matrix \cite{Hesthaven:2008} with entries
\begin{equation}
  \mathcal{V}_{ji}=P_i(\xi_j).
\end{equation}
Applying $V^{-1}$ to both sides of Eq.\ \eqref{eq:appuv} directly gives
\begin{equation}\label{eq:appvu}
\boldsymbol{v}=\mathcal{V}^{-1}\boldsymbol{u}.
\end{equation}
Step (1) of the grid-adaptation workflow in Fig.\ \ref{fig:flow} uses Eq.\ \eqref{eq:appvu}, and step (5) uses Eq.\ \eqref{eq:appuv}.
With the LGL nodes, the matrix $\mathcal{V}$ is well conditioned, so its inverse always exists.

For a subdomain $[a^k,b^k]$, the LGL nodes are $\xi_j^k=a^k+(1+\xi_j)(b^k-a^k)/2$, where $\xi_j$ are the reference LGL nodes on $[-1,1]$.
The modal expansion is written in terms of the reference Legendre polynomials through the affine coordinate $\eta(\xi)=2(\xi-a^k)/(b^k-a^k)-1$, so the Vandermonde matrix on this subdomain has entries
\begin{equation}\label{eq:appVk}
(\mathcal{V}^k)_{ji}=P_i(\eta(\xi_j^k))=P_i(\xi_j)=\mathcal{V}_{ji}.
\end{equation}
It is therefore independent of the subdomain, and we omit the index $k$.

\section{Decomposition and reconstruction algorithms}\label{app:algo}

Alpert's multiwavelet theory is rich and interesting, but here we only make use of the decomposition and reconstruction algorithms.
For simplicity, we present only the decomposition and reconstruction formulas and the computation of the mask coefficients.
Further details can be found in Ref.\ \cite{Alpert:1993,Alpert:2002,HOVHANNISYAN:2014,Geronimo:2013,Geronimo:2017}.

For a pair of sibling subdomains at level $l$, with modal coefficients $\boldsymbol{v}^{l,k-1}$ and $\boldsymbol{v}^{l,k}$, the pair is merged by the \emph{decomposition algorithm},
\begin{subequations}\label{eq:decomp}
\begin{align}
\boldsymbol{A}^{l-1,k/2} &= \tilde{H}^0\boldsymbol{v}^{l,k-1}+\tilde{H}^1\boldsymbol{v}^{l,k},\\
\boldsymbol{D}^{l-1,k/2} &= \tilde{G}^0\boldsymbol{v}^{l,k-1}+\tilde{G}^1\boldsymbol{v}^{l,k}.
\end{align}
\end{subequations}
Here $\boldsymbol{A}^{l-1,k/2}$ are the approximation coefficients and $\boldsymbol{D}^{l-1,k/2}$ the detail coefficients; both are column vectors with $p$ entries.
The matrices $\tilde{H}^0$, $\tilde{H}^1$, $\tilde{G}^0$, and $\tilde{G}^1$ are $p\times p$.
Note that the approximation coefficients are exactly the modal coefficients of the parent of the pair,
\begin{equation}
\boldsymbol{v}^{l-1,k/2}=\boldsymbol{A}^{l-1,k/2}.
\end{equation}

A subdomain $(l,k)$ with modal coefficients $\boldsymbol{v}^{l,k}=\boldsymbol{A}^{l,k}$ can be split into two equal-width subdomains $(l+1,2k-1)$ and $(l+1,2k)$, whose modal coefficients are
\begin{subequations}\label{eq:comp}
\begin{align}
\boldsymbol{v}^{l+1,2k-1} &= \bar H^{0\mathrm{T}}\!\boldsymbol{A}^{l,k}+\bar G^{0\mathrm{T}}\boldsymbol{D}^{l,k},\\
\boldsymbol{v}^{l+1,2k} &= \bar H^{1\mathrm{T}}\!\boldsymbol{A}^{l,k}+\bar G^{1\mathrm{T}}\boldsymbol{D}^{l,k}.
\end{align}
\end{subequations}
This is called the \emph{reconstruction algorithm}; it is the inverse of the decomposition algorithm.
Here $\bar H^0$, $\bar H^1$, $\bar G^0$, and $\bar G^1$ are $p\times p$ matrices, and the superscript $\mathrm{T}$ denotes the transpose.

The decomposition algorithm is also called the multiwavelet transform and is denoted by the operator $\mathcal{M}$; the reconstruction algorithm is also called the inverse multiwavelet transform and is denoted by $\mathcal{M}^{-1}$.
In the decomposition algorithm, the approximation coefficients $\boldsymbol{A}$ describe the trend of the solution within a pair of sibling subdomains, while the detail coefficients $\boldsymbol{D}$ describe the details added to the trend.
For a pair of sibling subdomains, if their detail coefficients are small, even smaller than $\epsilon_\mathrm{c}$, then we consider that the solution has few details within the pair and can be resolved by the parent subdomain, so we merge the pair using the decomposition algorithm.
If the detail coefficients of the pair are large, reaching or even exceeding $\epsilon_\mathrm{r}$, then the pair of sibling subdomains cannot resolve the features of the current solution, so we split the two subdomains separately using the reconstruction algorithm, obtaining two new pairs of sibling subdomains.
Note that merging sibling subdomains discards the detail coefficients, which perturbs the solution and thus introduces an error; splitting a subdomain must use zero details, and therefore introduces no error.

The matrices $\bar H^0$, $\bar H^1$, $\bar G^0$, $\bar G^1$ are called the primal mask coefficients, while $\tilde{H}^0$, $\tilde{H}^1$, $\tilde{G}^0$, $\tilde{G}^1$ are called the dual mask coefficients.
We next describe how they are computed.

As in a general multiresolution analysis, Alpert's multiwavelet basis consists of two families of functions, the scaling functions $\phi$ and the wavelet functions $\psi$.
The orthonormal scaling functions are defined as
\begin{equation}\label{eq:appphi}
\phi_j(x)=
\begin{cases}
  \sqrt{2j+1}\,P_j(2x-1), & x\in(0,1), \\
  0, & x\notin(0,1),
\end{cases}
\end{equation}
where $j=0,1,\dots,p-1$ and $P_j(x)$ is the standard Legendre orthogonal polynomial of degree $j$.
The wavelet functions $\psi_j(x)$ cannot be written down directly; they are obtained from the scaling functions through the two-scale relations once the mask coefficients have been computed, and here we do not need their explicit form.
The orthonormal mask coefficients $H^0_{ij}$ are the matrix elements
\begin{equation}\label{eq:appH0}
H^0_{ij} = \sqrt{2}\int_0^{1/2}\phi_i(x)\phi_j(2x)\,\mathrm{d}x.
\end{equation}
Using Gauss quadrature, they can be evaluated on the Legendre-Gauss (LG) nodes,
\begin{equation}\label{eq:appH0num}
H^0_{ij} = \frac{1}{\sqrt{2}}\sum_{m=0}^{p-1}w_m\,\phi_i(x_m/2)\phi_j(x_m),
\end{equation}
where $x_m$ are the LG nodes on $(0,1)$ and $w_m$ the associated weights.
The integrand $\phi_i(x)\phi_j(2x)$ is a polynomial of degree at most $2p-2$, so Eq.\ \eqref{eq:appH0num} is exact.
The matrix elements $H^1_{ij}$ are
\begin{equation}\label{eq:appH1}
H^1_{ij}=(-1)^{i+j}H^0_{ij}.
\end{equation}

We choose $G^0$ and $G^1$ so that $[H^0,H^1]$ and $[G^0,G^1]$ together form a $2p\times2p$ orthogonal matrix.
Equivalently, the rows of $[G^0,G^1]$ form an orthonormal basis of the null space of $[H^0,H^1]$, which is the orthogonal complement of its row space.
Since the rows of $[H^0,H^1]$ are orthonormal, this null space has dimension $p$, so such a basis exists; $G^0$ and $G^1$ are the first and last $p$ columns of $[G^0,G^1]$.
Although the $G^0$ and $G^1$ obtained in this way do not satisfy the symmetry, they are sufficient for the decomposition and reconstruction algorithms.

Let
\[
S=\operatorname{diag}(\sqrt{2j+1})_{j=0}^{p-1}.
\]
The functions $\phi_j$ in Eq.\ \eqref{eq:appphi} form an orthonormal basis.
The primal basis, in which the modal coefficients are represented, is $\bar\phi_j(x)=S_{jj}^{-1}\phi_j(x)=P_j(2x-1)$, and the dual basis is $\tilde\phi_j(x)=S_{jj}\phi_j(x)=(2j+1)P_j(2x-1)$; they are biorthogonal, $\langle\tilde\phi_i,\bar\phi_j\rangle=\delta_{ij}$ on $(0,1)$.
Combining this biorthogonality with the two-scale relations, the primal masks are
\begin{equation}
\begin{alignedat}{2}
\bar H^0 &= S^{-1}H^0S, &\quad \bar H^1 &= S^{-1}H^1S, \\
\bar G^0 &= S^{-1}G^0S, &      \bar G^1 &= S^{-1}G^1S,
\end{alignedat}
\end{equation}
and the dual masks are
\begin{equation}
\begin{alignedat}{2}
\tilde H^0 &= SH^0S^{-1}, &\quad \tilde H^1 &= SH^1S^{-1}, \\
\tilde G^0 &= SG^0S^{-1}, &      \tilde G^1 &= SG^1S^{-1},
\end{alignedat}
\end{equation}
where $H^0$, $H^1$, $G^0$, and $G^1$ are the orthonormal masks computed above.

\bibliography{AMDG.bib}

\end{document}